\documentclass[sigconf]{acmart}

\AtBeginDocument{
  \providecommand\BibTeX{{%
    \normalfont B\kern-0.5em{\scshape i\kern-0.25em b}\kern-0.8em\TeX}}}

\usepackage{verbatim}

\usepackage{soul,xcolor}
\setstcolor{blue}
\newcommand{\edit}[1]{\textcolor{black}{#1}}

\AddToHook{env/quote/begin}{\small\color{black!50}}

\copyrightyear{2027}
\acmYear{2027}
\setcopyright{cc}
\setcctype{by}
\acmConference[CHI EA '27]{Proceedings of the Extended Abstracts of the 2027 CHI Conference on Human Factors in Computing Systems}{May 10--14, 2027}{Pittsburgh, PA, USA}
\acmBooktitle{Proceedings of the Extended Abstracts of the 2027 CHI Conference on Human Factors in Computing Systems (CHI EA '27), May 10--14, 2027, Pittsburgh, PA, USA}
\acmDOI{10.1145/3856832.3871972}
\acmISBN{979-8-4007-3073-3/2027/05}

\usepackage{colortbl}
\usepackage{multirow}
\usepackage{hhline}
\usepackage{tabularx}

\newcolumntype{L}[1]{>{\raggedright\arraybackslash}p{#1}}

\begin{document}

\title[Tools for Thought]{Tools for Thought: AI Tools for Evolving Thinking \\in Evolving Environments}


\author{Kenneth Holstein}
\email{ken.holstein@epfl.ch}
\affiliation{
  \institution{EPFL}
  \city{Lausanne}
  \country{Switzerland}
}

\author{Jiayin Zhi}
\email{jzhi@uchicago.edu}
\affiliation{%
  \institution{University of Chicago}
  \city{Chicago}
  \state{Illinois}
  \country{USA}
}

\author{Tim Zindulka}
\email{tim.zindulka@uni-bayreuth.de}
\affiliation{%
  \institution{University of Bayreuth}
  \city{Bayreuth}
  \country{Germany}
}

\author{Janet Johnson}
\email{janet.johnson@canterbury.ac.nz}
\affiliation{%
  \institution{University of Canterbury}
  \city{Christchurch}
  \country{New Zealand}
}

\author{Rifat Mehreen Amin}
\email{rifat.amin@ifi.lmu.de}
\affiliation{
  \institution{LMU Munich}
  \city{Munich}
  \country{Germany}
}

\author{Carlos Rafael Catalan}
\email{c.catalan@samsung.com}
\affiliation{%
  \institution{Samsung R\&D Institute Philippines}
  \city{Manila}
  \country{Philippines}
}

\author{Peter Dalsgaard}
\email{dalsgaard@cavi.au.dk}
\affiliation{%
  \institution{Aarhus University}
  \city{Aarhus}
  \country{Denmark}
}

\author{Maximilian Eder}
\email{max.eder@tum.de}
\affiliation{%
  \institution{TU Munich}
  \city{Munich}
  \country{Germany}
}

\author{Nick von Felten}
\email{nick.vonfelten@unisg.ch}
\affiliation{%
  \institution{University of St. Gallen}
  \city{St. Gallen}
  \country{Switzerland}
}

\author{Patricia Kahr}
\email{patricia.kahr@uzh.ch}
\affiliation{%
  \institution{University of Zurich}
  \city{Zurich}
  \country{Switzerland}
}

\author{Gonzalo Ramos}
\email{ramos@isir.upmc.fr}
\affiliation{%
  \institution{CNRS}
  \city{Paris}
  \country{France}
}

\author{Leon Reicherts}
\email{leon.reicherts@unisg.ch}
\affiliation{%
  \institution{University of St. Gallen}
  \city{St. Gallen}
  \country{Switzerland}
}

\author{Sean Rintel}
\email{serintel@microsoft.com}
\affiliation{%
  \institution{Microsoft Research}
  \city{Cambridge}
  \country{United Kingdom}
}

\author{Advait Sarkar}
\email{advait@microsoft.com}
\affiliation{%
  \institution{Microsoft Research}
  \city{Cambridge}
  \country{United Kingdom}
}

\author{Lev Tankelevitch}
\email{lev.tankelevitch@microsoft.com}
\affiliation{%
  \institution{Microsoft Research}
  \city{Cambridge}
  \country{United Kingdom}
}

\author{Zelun Tony Zhang}
\email{zelun.tony.zhang@tum.de}
\affiliation{%
  \institution{TU Munich}
  \city{Munich}
  \country{Germany}
}
\affiliation{
    \institution{Munich Center for Machine Learning (MCML)}
    \city{Munich}
    \country{Germany}
}

\renewcommand{\shortauthors}{Holstein et al.}


\begin{abstract}


AI-based tools for thought (TfT) are often designed and evaluated with a focus on immediate interactions and near-term cognitive impacts. 
Yet many pressing concerns about AI and human cognition unfold over longer time horizons---for example, 
deskilling, never-skilling, and longer-term effects on human work, collaboration, and communication.
Building on the CHI 2025 and 2026 TfT workshops, which mapped the field of TfT and moved toward operationalisation, this third edition asks how we can design and evaluate TfTs in ways that account for how human thinking may \emph{evolve} over time. 
We invite participants to examine this challenge across various scales---from individuals to groups, and from shorter to longer timescales---combining insights across disciplines to propose new design and evaluation approaches.
This workshop aims to grow the TfT community and produce a shared, ``living'' research agenda that will be used both to set direction for the field and track its progress over time.

\end{abstract}






\maketitle

\section{Motivation and Goals}
\label{Motivation}

\looseness=-1
By \textit{Tools for Thought (TfTs)}, we refer to sociotechnical systems that are designed and evaluated not only for what people produce with them, but also for how they affect people's thinking.
At CHI '25 and '26, the TfT workshop \cite{tankelevitchToolsThoughtResearch2025, zhang2026tools} 
has differentiated itself from other AI-related workshops by centring on how AI affects the way people think, from critical thinking and creativity to metacognition and memory, and by bridging these impacts to design practice for building tools that protect and augment people's own thinking.
Building on the foundational questions highlighted in the CHI'25 workshop, last year's workshop moved toward the operationalisation of TfTs.
In particular, it focused on the outcomes a TfT should help people achieve in order to effectively augment and protect cognition
, on design and usage strategies for achieving these outcomes, and on the conditions required for the successful adoption and integration of TfTs into people's workflows.

\looseness=-1
In the third edition of the CHI Tools for Thought workshop, we will advance these conversations by exploring how we can design and evaluate TfTs 
to account for the ways human thinking may \textit{evolve} over time. This focus is timely. Since the first CHI TfT workshop in 2025, its driving questions have received growing attention in both the CHI community and in broader public discourse. Notably, many of the concerns that animate current discourse -- such as risks of deskilling \cite{budzyn2025endoscopist,shen2026ai,zhi2026investigating,bastani2025generative} or never-skilling \cite{ke2026ai,prather2024widening} through continued use of AI tools, or uncertainties about impacts of AI on the future of human work \cite{ehsan2026future,kawakami2026ai,shao2025future,brynjolfsson2025canaries, kahr2025good} -- center on phenomena that evolve over time, making them difficult to observe and understand when focusing only on immediate interactions and near-term cognitive impacts.

\looseness=-1
At a broader level, we are in a time of rapid change: AI capabilities advance each month \cite{aiindex2026}, agentic systems increasingly take on tasks that people used to do themselves \cite{handa2025economic,zhi2026does}, and institutions are expanding AI access for their members \cite{harvard2026claude, uchicago2026claude}. 
As a result, the cognitive work that remains with humans, and the skills we consider worth preserving or developing, may look quite different a few years from now. 
Research on TfTs must grapple with this, both because the environments in which TfTs are used keep evolving and because cognition itself is often reshaped by the technologies we think with \cite{hollan2000distributed,kirsh2013embodied}. Our findings about today's tools and users, therefore, may not hold for those of tomorrow.

\looseness=-1
In this year's workshop, we will bring together the CHI TfT community to collaboratively map how research in this area can \textit{evolve} to better account for \textit{evolving} cognition in \textit{evolving} environments. 
We invite participants to explore this question across various scales, from (1) individual to collective cognition and from (2) shorter to longer timescales, and to consider how these scales may interact.

\looseness=-1
\textbf{Accounting for evolution: from individual to collective cognition.} 
As people work with technologies over time, their thinking evolves, as does the kind of support they need. 
For example, AI tools designed to augment users' thinking may provide benefits in some aspects in the near term, while inadvertently weakening or eroding other aspects in the longer term \cite{budzyn2025endoscopist,crowston2025deskilling,zhi2026investigating}. Meanwhile, AI tools that help upskill and develop users' own cognitive capacities may become less useful with continued use, unless they are designed to adapt to users' evolving needs \cite{holstein2020conceptual, osterlund2024supporting}. 
\textit{Rather than treating humans as static, how can we design TfTs in ways that account for individual cognitive evolution? What approaches can we develop or adapt from adjacent fields to effectively measure such changes---both to understand tools' impacts and as a foundation for dynamic interventions?}

\looseness=-1
Beyond the TfTs that individuals bring into group work, group-level TfTs are also becoming increasingly common, with AI taking on roles including facilitating discussion, supporting shared understanding, and participating in deliberative decision-making \cite{chen2025maintaining,chiang2024enhancing,g2026felt,rayan2024exploring}. 
Insights about individual cognition may not straightforwardly transfer to AI's influence on collective cognition \cite{j2025augmenting,lee2025beyond, johnson2025exploring}, since groups think and evolve in ways not reducible to their individual members. In a single collaborative session, groups may offload valuable communication and coordination work to a tool; over longer time horizons, they may develop shared norms for regulating their collaboration and AI's influence on it, which may in turn change the support they need. 
\textit{How can we design TfTs to sustainably enhance collective cognition, when group practices and capacities are ever-evolving?} And \textit{how can we understand and measure such evolving phenomena to support the design of more dynamic TfTs?}




\looseness=-1
\textbf{Accounting for evolving cognition from shorter to longer timescales.} People's thinking can change over hours, weeks, or years, and these changes can affect how well a TfT works. 
For example, the ``novelty effect,'' in which early fascination with a new technology diminishes and long-term use diverges from initial interactions \cite{ployhart2010longitudinal, sung2009robots}, has been observed with many technologies, 
and likely impacts TfTs as well. 
Given this understanding, \textit{how might we design TfTs such that they can support people's thinking beyond early interactions or a single point in time?} 
And \textit{how can we design TfTs whose benefits are sustained as users' familiarity, practices, capacities, and needs evolve over time?}

\looseness=-1
\textbf{Contributions.} Workshop participants are invited to contribute brief submissions describing new TfT system prototypes, measurement approaches, empirical studies, syntheses and conceptual frameworks, or position papers that consider how the design and evaluation of TfTs can better account for or be part of \textit{change} at one or more of these levels. Submissions will be encouraged to draw new interdisciplinary connections. As just one example, fields such as \textit{AI in Education} and the \textit{Learning Sciences} have established concepts and practices to support the design and evaluation of tools that dynamically adapt their support as human thinking evolves. Yet these ideas are rarely applied in HCI research on AI TfTs for \textit{augmentation}, beyond education settings~\cite{berger2026human,buccinca2026offline,crowston2025deskilling}. \textit{What concepts, theories, and methods from these and other fields could CHI TfT research adapt to better account for change?} Authors are also invited to reflect on what change means for the knowledge we generate as a community: \textit{In this fast-evolving landscape, how might the CHI TfT community generate knowledge that outlives a given technological moment? (And to what extent should we aim at this goal?)}
%
%

\section{Workshop Activities}
We propose a 180-minute workshop, divided into two 90-minute sessions. Building on what worked well in last year's workshop, to make the best use of time the 2027 workshop will be organised around small groups working on specific topics. The group-based format should help participants quickly identify overlaps and target specific TfT aspects that they are all interested in and want to further explore during (and beyond) the workshop.

\subsection{Before the Workshop}
Workshop submissions consist of (a) a workshop paper (up to four pages without references, 2-column template) and (b) the completion of a ``contact card'' in Miro or via an accessible web form that allows participants to provide their contact information and a brief (1 to 2 sentence) position statement that connects their paper to the theme of the workshop.
Accepted submissions will be thematically clustered by the organisers to form workshop groups \edit{of 5 to 10}. 

Once groups are established, participants will be asked to read the submissions of their group members to establish a good understanding within groups prior to the workshop, and to provide a scaffold for conversations and collaborations during the workshop. We will emphasise the importance of this throughout the submission phase and before the workshop. During this stage, participants may also request switching their group. Contact cards for all workshop participants will also be shared\edit{, with consent,} with every participant to support broader familiarisation before the workshop and to help participants keep in touch after the workshop.

\subsection{During the Workshop}
The bulk of the workshop time will be allocated to work within the groups. \edit{Attendance by authors with accepted workshop papers will be prioritized. Given that groups will be pre-established based on authors' contributions, organizers will prepare printed summaries of group themes to allow non-author attendees to browse groups at the start of the workshop. Workshop facilitators will also assist in allocating non-authors to groups based on their interests and group capacity.} After an ice-breaker and aligning their interests, the groups will work in depth to develop a draft agenda for how future TfT research can better address their sub-theme. This will include a mapping exercise where participants identify what evolves, over what timescale, and where current TfT assumptions fail, as well as activities that help translate that into 5-6 concrete principles, recommendations, and research questions per group. After the group work, each group will pitch their results to the plenum during the final part of the workshop (see Table~\ref{tab:schedule}).

\begin{table}[h!]
  \centering
  \begin{tabular}{L{0.15\linewidth} L{0.75\linewidth}}
    \toprule
    \textbf{Time} & \textbf{Activity}\\
    \midrule
    20 min    &   Welcome and gathering in groups, within-group ice-breaker session\\
    20 min    &   Discussion of submissions, provocations, and group alignment\\
    45 min    &   Group work on research agendas\\
    5 min     &   Begin cross-group exchange: Participants visit other groups' work-in-progress, leave comments \\
    \addlinespace[0.2em]
    \textit{Break}     &   \textit{Coffee break, with encouragement to continue looking at other groups' work-in-progress}\\
    \addlinespace[0.2em]
    35 min    &   Continued group work on agendas\\
    50 min    &   Short pitches of group results to the plenary, followed by a synthesis discussion \\
    5 min     &   Next steps and closing reflections    \\
    \bottomrule
  \end{tabular}
  \caption{Proposed workshop schedule.}
  \label{tab:schedule}
\end{table}

\subsection{After the Workshop}
We will synthesise groups' outputs into a unified research agenda, building on the synthesis discussion at the end of the workshop. 
In keeping with our focus on dynamic, evolving processes, this will culminate in a \textit{living online document} rather than a static report. In addition to linking to workshop contributions, this dynamic document will track evidence of the community's progress toward the agenda over time. We will set up an agentic workflow that will regularly scan HCI venues for new papers that may exemplify recommendations set out in the agenda. While papers surfaced through the automated workflow will be presented as tentative matches, visitors to this page will have the options to (1) endorse or edit linkages between papers and parts of the agenda, and to (2) manually add new papers and linkages.


\section{Offline Materials}
We will use last year's workshop website (\url{https://ai-tools-for-thought.github.io/workshop/}) to share information, including advance publication of accepted submissions. 
Post-workshop, the resulting research agenda will be shared on the website and on social media. 
For asynchronous communication among participants before, during, \& post-workshop, we will use the existing TfT Discord channel.

\section{Publishing Plans}
Paper submissions will be stored and distributed via GitHub and linked through the workshop website.

\section{Note About Past Workshops}

This workshop is a follow-up to the CHI'25 and CHI'26 \textit{Tools for Thought} workshops, 
which brought together 56 and 42 participants, respectively, following 72 submissions (34 accepted) in 2025 and 47 submissions (33 accepted) in 2026.
Building on the CHI'25 workshop's focus on mapping the field and the CHI'26's focus on operationalising frameworks, principles, and tools,
the 2027 edition turns to \textit{change over time}:
how TfTs can be designed and evaluated to better account for the ways human thinking can evolve over longer periods of time. We ask how HCI can understand, anticipate, and design for these dynamics.



\section{Organisers}


Our team brings together a wide range of perspectives on TfTs, spanning both academic and industry researchers with diverse backgrounds and levels of seniority. We include a mix of new and returning workshop organisers, with expertise spanning HCI, computer science, cognitive science, learning sciences, communication, journalism, and information science. All organisers will review submissions, take part in developing and assigning workshop groups, and moderate and document group discussions during the workshop. The lead organisers (first five authors) additionally handle tasks like review coordination, communication with participants, site handling, or post-workshop synthesis coordination.

\textbf{Ken Holstein} is an Assistant Professor at EPFL. His research explores how we might design AI systems to augment, protect, and bring out the best of human cognition in real-world decision-making, design, and collaboration contexts. 

\textbf{Jiayin Zhi} is a PhD student at the University of Chicago. Her research studies how AI changes people’s thinking, learning, and judgment, and how to identify, measure, respond to, and design for these changes. 

\textbf{Tim Zindulka} is a PhD student at the University of Bayreuth, Germany. 
His research examines AI-assisted writing as a form of thinking, focusing on the impact of interaction design on cognitive load, adaptable writing/thinking environments~\cite{Zindulka2026MakingTools}, and memory gaps around human- and AI-generated content~\cite{Zindulka2026AIMemoryGap}.

\textbf{Janet Johnson} is a Lecturer at the University of Canterbury and is affiliated with the University of Michigan. Her research explores how AI and extended reality (XR) can be leveraged to support complex teamwork, with a focus on balancing computational augmentation with human agency in group settings. 

\textbf{Rifat Mehreen Amin} is a doctoral researcher at LMU Munich. 
In her research, she investigates how explicit, non-linear representations of interaction, such as branching, composition, and visualization, can improve users' ability to explore, understand, and control generative workflows \citep{promptcanvasAmin, emoarcAmin}. 

\textbf{Carlos Rafael Catalan} is a researcher at Samsung R\&D Institute Philippines. He earned his Masters in Computer Science from Georgia Institute of Technology. His research focuses on designing AI coding agents that support software engineers' task efficiency while maintaining their cognitive agency.

\textbf{Peter Dalsgaard} is a Full Professor and director of the Centre for Digital Creativity at Aarhus University. He explores digital technologies from a human-centered perspective with a focus on how humans use technology to think \& create in new ways. 

\textbf{Maximilian Eder} is a doctoral researcher at TUM, investigating how AI shapes human behaviour and society. His current work explores how sycophancy and personalisation in language models influence people's beliefs and trust. 

\textbf{Nick von Felten} is a doctoral researcher at the University of St. Gallen, Switzerland. He investigates the psychological effects of AI across the interaction lifecycle, spanning ambient exposure, anticipation, active use, and long-term effects, with the goal of designing AI tools calibrated to human cognitive tendencies \citep{vonfelten2025biasedmindsmeetbiased, isolationinteractionistperspectivehuman}.

\textbf{Patricia Kahr} is a postdoctoral researcher at University of Zurich. Her research examines long-term human-AI interactions for appropriate reliance, spanning individual \& group decision-making and AI's societal impact. Her work aims to foster HCI that prevents complacency, preserves agency, \& supports responsible judgment. 

\textbf{Gonzalo Ramos} is a researcher at \textit{Centre National de la Recherche Scientifique} (CNRS) working at the intersection of HCI, Design, and AI to protect and augment people's agencies and capabilities. 
He was a Principal Researcher at Microsoft Research in Redmond \& part of the Tools for Thought team at Microsoft Research Cambridge. 

\textbf{Leon Reicherts} is a postdoctoral researcher at the  University of St. Gallen. He was previously part of the \textit{Tools for Thought} group~\cite{MicrosoftT4T} at Microsoft Research. He studies how (Gen)AI tools affect and augment human cognition -- particularly decision-making and learning -- and how they can be best designed to support it.

\textbf{Sean Rintel} is a Senior Principal Research Manager at Microsoft Research where he co-leads \textit{Tools for Thought} project \cite{MicrosoftT4T}. His research is currently focused on AI  collaboration and intentional meetings. 

\textbf{Advait Sarkar} is a researcher at Microsoft, and lecturer at the University of Cambridge and University College London. He studies the effects of GenAI on knowledge work, productivity, and creativity. He leads a research agenda aimed at enhancing critical thinking with GenAI~\cite{sarkar2024copilot,sarkar2024intention} in Microsoft's \textit{Tools for Thought} group~\cite{MicrosoftT4T}. 

\textbf{Lev Tankelevitch} is a researcher at Microsoft Research within the \emph{Tools for Thought} group \cite{MicrosoftT4T}. His research uses metacognition as a lens to augment intentionality and human-AI interaction in collaborative knowledge work. He has a background in behavioural science and in cognitive neuroscience. 

\textbf{Tony Zhang} is a postdoctoral researcher at TU Munich \& Munich Center for
Machine Learning. He is currently researching how educational generative AI tools can be built for learner curiosity and active engagement rather than passive consumption. 

\section{Call for Participation}

The third edition of the CHI Tools for Thought workshop will explore how we can design and evaluate TfTs in ways that account for how human thinking may \textit{evolve} over time. 
By TfTs, we mean AI tools designed not only to help people achieve their goals, but also to protect and augment human thinking.
We invite researchers, designers, and practitioners to submit a paper (up to four pages, excluding references) exploring how TfTs can better account for individual-level evolution, as people's thinking and support needs evolve with continued AI use, and/or group-level evolution, as collaborative practices shift over time. 
We welcome contributions that consider cognitive evolution at different timescales, from hours to weeks, to months, or years. Submissions may include new system prototypes, measurement approaches, empirical studies, syntheses and frameworks, or position papers.

Besides the paper, authors will be required to create a ``contact card'' to support familiarisation and help participants stay in touch after the workshop. 
Submissions will be thematically clustered by the organisers to form workshop groups.
During the workshop, groups will discuss their submissions and develop research questions, principles, recommendations, frameworks, design ideas, or measurement approaches, before pitching their results to the other participants. These outputs will contribute to a shared, ``living'' research agenda for the TfT community.

Submissions can be made via the workshop website (\url{https://ai-tools-for-thought.github.io/workshop/}), where accepted papers will also be published. At least one author of each accepted submission must participate in the workshop. We expect around 45 participants for the 180-minute workshop.

\bibliographystyle{ACM-Reference-Format}
\bibliography{main.bib}


\appendix

\end{document}